\documentclass[submission,copyright]{eptcs}
\providecommand{\event}{ThEdu'26} 

\usepackage{iftex}

\ifpdf
  \usepackage{underscore}         
  \usepackage[T1]{fontenc}        
\else
  \usepackage{breakurl}           
\fi

\usepackage{amsmath}

\usepackage{cleveref}
\usepackage[inline]{enumitem}

\crefname{table}{Table}{Table}
\crefname{section}{Section}{Section}

\usepackage{xurl}
\usepackage{hyperref}
\usepackage{graphicx}
\usepackage{nicefrac}

\title{Teaching Isabelle to Secondary-School Students:\\A Case Study}
\author{Paul Baumgartner
\institute{Technical University of Munich\\
Munich, Germany}
\email{paulmo.baumgartner@tum.de}
\and
Daniel Luckhardt
\institute{University of Surrey\\
Guildford, UK}
\email{\quad d.luckhardt@posteo.de}
}
\def\titlerunning{Teaching Isabelle to Secondary-School Students}
\def\authorrunning{P. Baumgartner \& D. Luckhardt}
\begin{document}
\maketitle

\begin{abstract}
    In German secondary education, students' exposure to proof-writing is typically limited to simple term rewriting, informal arguments, and the use of computer algebra systems.
    The \textit{Deutsche SchülerAkademie} is a program offering intensive academic level summer courses to secondary-school students in their final two years before graduation.
    Within this context, a course aimed at teaching students the basics of Isabelle/HOL was conducted, culminating in the formalization of the students' own correctness proof of the RSA cryptosystem. The authors participated in this course, one as a student and the other as an instructor.
    
    In this paper, we describe the aims and the framework of the course as well as the resulting curriculum. 
    Furthermore, we discuss the difficulties faced by the students and how these were addressed. 
    Finally, we reflect on  the students' achievements and possibilities for further improvement.
\end{abstract}
    
\section{Introduction}

In German secondary education, proof-writing is usually encountered only in a limited number of settings, for example in elementary geometry, algebraic transformations, induction-like arguments, or informal justifications accompanying calculations.  At the same time, students often use digital mathematical tools, most prominently computer algebra systems, without being required to make the logical structure of an argument explicit.  Proof assistants therefore occupy an interesting intermediate position, requiring the user to state hypotheses, goals, definitions, and proof steps with considerable precision.

Although Interactive Theorem Provers (ITPs) are not (yet) an established part of curricula, several pilot projects have integrated this technology into undergraduate teaching. In Portugal, a rule-based theorem prover for introducing proofs in secondary-school geometry was tested with seventh-year students, approximately twelve years of age \cite{TelesSantosQuaresma2023}. In Germany, similar but more surface-level experiences have also been made in courses featuring secondary-school students aged around 13 and 14 \footnote{Dorothea Brandt (2023): \textit{Personal communication}. Referentin Akademien, Bildung \& Begabung.}. Their course revolved around proving the correctness of known algorithms.

At university level, proof assistants have been used with first-year students, for instance in an experiment using two proof assistants to teach the concept of proof \cite{FirstYearTwoProofAssistants2024}.  
In France, Coq-based work includes teaching material on divisibility and binomial identities \cite{BoldoClementHamelinMayeroRousselin2025}.
Furthermore, a pedagogical experiment was conducted: mathematics and computer science students in their first semester post secondary-school took an eighteen-hour hands-on course on formal proofs \cite{KerjeanMayeroRousselin2025}.

In this paper, we present a case study regarding the design and execution of an Isabelle/HOL course aimed at secondary-school students. The course was conducted within the context of the \textit{Deutsche SchülerAkademie} (DSA), an intensive academic summer program for highly talented and motivated students typically aged 16 to 18. Unlike short introductory interventions, the DSA format provided a comparatively large amount of course time, namely 53 hours, allowing the course to be organized around an overarching formalization project---rather than focusing on isolated toy examples. 
The course's objective was to formalize the students' own correctness proof of the RSA cryptosystem. To achieve this, students studied elementary number theory, the extended Euclidean algorithm, Fermat's little theorem, as well as elementary group theory with Lagrange's theorem as an application.

Our perspective is internal to this course. One author participated as a student, while the other co-designed and taught the course. This allows us to uniquely combine the instructor's view of the curriculum and organizational constraints with the participant's view of the learning process.

The remainder of the paper is organized as follows: We first describe the institutional constraints of the DSA program and how they influenced the course design (cf.\ \cref{sec:constraints}). In \cref{sec:courseStructure} we present the resulting course outline and the assignments of formalization projects to groups. \Cref{sec:challenges} then discusses the main challenges faced by the students and \cref{sec:overcomingChallenges} the measures used to mitigate them. We conclude with reflections on what the students achieved (cf.\ \cref{sec:outcome}) and with suggestions for improving similar courses in the future (cf.\ \cref{sec:conclusion}).

\section{Outline of the course} \label{sec:outline}

\subsection{Constraints of the DSA program and orientation} \label{sec:constraints}
The course contribution to the DSA was initiated by the second author and prepared with the assistance of a second instructor.
Being conducted within the organizational and pedagogical framework of the DSA, the following constraints arose: 
\begin{enumerate}
    \item 
        \textbf{Students aged between 16 and 18 from all over Germany.}
    \item
        \textbf{Highly talented students}. The students are within a lower single-digit percentage of the most talented from an age cohort, see Appendix~\ref{sec:selectiveness} for a rough estimate.
    \item\label{lst:motivationQualification}
        \textbf{Motivated and qualified students.} 
        Each student can list up to three courses from a broad selection (science and humanities) according to their preferences and is subsequently assigned to one of them. 
        Moreover, the German educational landscape offers a plethora of opportunities for students to engage with specific scientific topics beyond the school curriculum (including competitions in computer science \cite{BWINF} and mathematics \cite{JugendTrainiertMathematik}).
        It should be noted that due to various constraints, some students were assigned only to their third/last preference. 
        Furthermore, the aforementioned opportunities are disseminated at schools to highly varying degree.
        Nevertheless, in a majority of cases, a high motivation for the specific course topic can also be assumed.
    \item 
        \textbf{Number of course hours: 53.}
    \item 
        \textbf{Block course (duration of 16 days).}
        Several courses are bundled into an ``academy'' comprising about a hundred participants.
    \item\label{lst:homeAssignment}
        \textbf{Comprehensive preparatory home assignments.} These are intended for participants to independently develop an understanding of a specific scientific topic (in most cases an excerpt of an academic-level text) and present their findings to others during the ``academy''.
    \item\label{lst:rotation}
        \textbf{Mid-course presentation} of the course topic to other participants of the ``academy''.
    \item\label{lst:doku}
        \textbf{Preparation of documentation by the students,} i.e.\ an exposition of the course subject.
    \item\label{lst:hardware}
        \textbf{Students generally have to provide their own hardware.}
    \item 
        \textbf{Number of participants: 16.}
    \item 
        \textbf{There are two instructors.}
\end{enumerate}

As for the background of the instructing author: He was holding a PhD in mathematics and was a postdoc in computer science (CS) at the time of the course. He is also a former DSA participant.
The other instructor was holding a Master's degree in logic and was doing his PhD in CS.
The intended focus of the course was for the students to develop an actual competence to formalize in Isabelle.
A long-term goal intended by the instructing authors was to collect experiences for including proof assistants into university first-year mathematical education.

In light of Constraint~\ref{lst:homeAssignment} it was necessary for the students to start familiarizing themselves with Isabelle on their own. In contrast, collected anecdotal experience\footnote{Christoph Benzmüller (2024): \textit{Personal communication}. Professor, Otto-Friedrich-Universität Bamberg.} suggested that an initial in-classroom exposure is more effective as at the beginning many questions and troubles including software related ones occur that can most effectively be dealt with in person.
To address the resulting conflict, it was decided to assign the participants to groups of two.
Each group should be given a specific topic.
The assignment to groups was based on
\begin{enumerate*}[label=(\arabic*)]
    \item 
        the participants level which was assessed through a poll and a quiz, and, 
    \item 
        by local proximity of their residences.
\end{enumerate*} 
Furthermore, these preparatory assignments made it necessary to provide the students with some kind of introductory script to Isabelle. 
The instructors opted to use simply use the manual prog-prove manual as provided by the Isabelle software.
This manual aims at a wide professional audience, but the instructors were at least partially aware of the fact that it would be too advanced in some respects for the students.
This decision was made despite that fact as the instructors were not aware of any suitable alternative and writing a tailored one of their own was outside their time budget.

To provide a leitmotif to the course, it was decided to work on a unifying formalization project subdivided into smaller projects to be assigned to the aforementioned groups. This was supposed to motivate the students and to relate to mathematics of practical relevance. Recognizing also Constraint~\ref{lst:hardware} the choice fell on the RSA cryptosystem.
The goals were therefore twofold: first, a correctness proof of the RSA algorithm; second, to export the de-/encryption functions of RSA into a programming language.
The crucial ingredients for the correctness proof are little Fermat's theorem and the extended Euclidean Algorithm over the natural numbers.
The former comes with an elementary proof using binominal coefficients and a more abstract one relying on the Lagrange theorem.

\subsection{Resulting outline of the course} \label{sec:courseStructure}
The resulting assignment of projects to groups is depicted in \cref{tab:assignements}.
\begin{table}
    \centering
    \begin{tabular}{rp{23em}p{11em}}
         Groups & subject matter or task  & primary cognitive do\-mains \footnotesize (according to revised Bloom's Taxonomy\cite{AndersonKrathwohl01})
         \\ \hline
        1 to 3 
            &  Chapters 2 to 4 of prog-prove, Isabelle's own introductory manual, providing the necessary prerequisites for proving in Isabelle.
            & remember, understand
        \\
        4 
            & Elementary proof of Fermat's little theorem.
            & apply, analyze
        \\
        5
            & Extended Euclidean algorithm. Defining the algorithm using definitions specified for Group~4. Proving its basic properties. Exporting this algorithm.
            & understand, apply, create
        \\
        6
            &  Elementary group theory following van der Waerden's classic textbook \cite{VanDerWaerdenAlgebra1955}.
            & analyze, create, evaluate
        \\
            7
            & Using group theory as introduced by the Isabelle library, Lagrange's theorem with little Fermat's theorem as a corollary is proved.
            & apply, analyze
        \\
        8
            &  Formalization of the RSA algorithm and proof of its correctness using results from Groups 4 and~5.
            & analyze, create
        \\ \hline\hline
        4, 5, 8
         &  Bonus: Join to export the RSA algorithm.
         & understand, create
    \\
    \end{tabular}
    \caption{Group assignments}
    \label{tab:assignements}
\end{table}
Typical assignees for Groups~1 to 3 were students with no math or CS exposure beyond regular school curriculum, addressing Constraint~\ref{lst:motivationQualification}.
Each group was supposed to start familiarizing themselves at home with Isabelle by working through selected prog-prove exercises.
Groups 4 to 8 would then have a glance at their respective projects at home in order to complete them during the course, while groups  1 to 3 were instead intended to continue training with basic exercises and to later help write the documentation (Constraint~\cref{lst:doku}), or join in with other groups to support them.

The course's schedule was designed as follows: Ample time was planned for the students to work by themselves, in their groups, or with other participants in Isabelle, with the instructors being available for support.
The first day included a brief introduction to mathematical logic with only sparse classical lecture-style input following over the next days.
The main focus was put on the groups presenting their projects to the course.
This was set to be completed before the presentation to the other groups (cf. Constraint~\ref{lst:rotation}) about halfway through the course.
The remainder of the course was left to finish the projects as well as the documentation (cf. Constraint~\ref{lst:doku}).
Each project was given to the students in form of a theory file containing instructions and a varying number of already defined definitions and theorems to be proved.
A somewhat polished version of these project files including sample solutions is available on Zenodo \cite{Luckhardt26}.
In addition to the group projects, students were given exercises each lesson.

\subsection{An Example}

In Appendix~\ref{sec:group5_assignment} you will find a sample assignment as issued to Group 5.
Note that in preparation, replacing a proof by a \texttt{sorry} had been forgotten (line 39)\footnote{In the polished version \cite{Luckhardt26} automated and replaced by Isabelle's native tag syntax.}.
At other places, students were given hints for the proofs.
The imports in the third line indicate that the project builds upon another project.
The project goes a bit beyond Project 4 in the way that participants should come up with an own definition and look into another manual by themselves. In contrast, the amount of labor (or proof steps to be written) was higher in Project 4.

\section{Challenges} \label{sec:challenges}
For students, one hurdle which became apparent was the multitude of implicitly required prerequisites for efficient usage of Isabelle. For instance, to use the theorems/simplification rules associated with a mathematical structure, students had to first understand the formalized definition of said structure; to understand the structure's definition, one had to understand the concept of recursion. When not using Interactive Theorem Provers, such intricate definitions are often substituted for less formal but easier to understand ones. Although it could be argued that such rigor is required to fully understand a topic, we would argue that in such a pre-undergraduate context, the goal is not to convey all the intricacies of a subject, but rather to give enough ``tooling'' for students to attack later problems on their own. In the authors' opinion, such concepts should be avoided or pushed to a later point in the course at which they can be addressed explicitly and accompanied by dedicated exercises.

Furthermore, the prog-prove manual was widely regarded as being too difficult for the students at times. Although the Isabelle manual describes \emph{what} things can be used, it does not describe \emph{why} things are as they are. In contrast, the exercises selected were retrospectively generally achievable and of adequate difficulty.

The unaccounted for level of prerequisite knowledge needed to guarantee the usage of Isabelle not only required more time, but was also actively described (and observed) to increase frustration amongst participants. Formulating a proof for the first time is hard enough---formalizing/testing an idea with the rigor required by ITPs made the process more tedious and---in some cases---unnecessarily hard.

\begin{figure}
    \centering
    \includegraphics[totalheight=6cm]{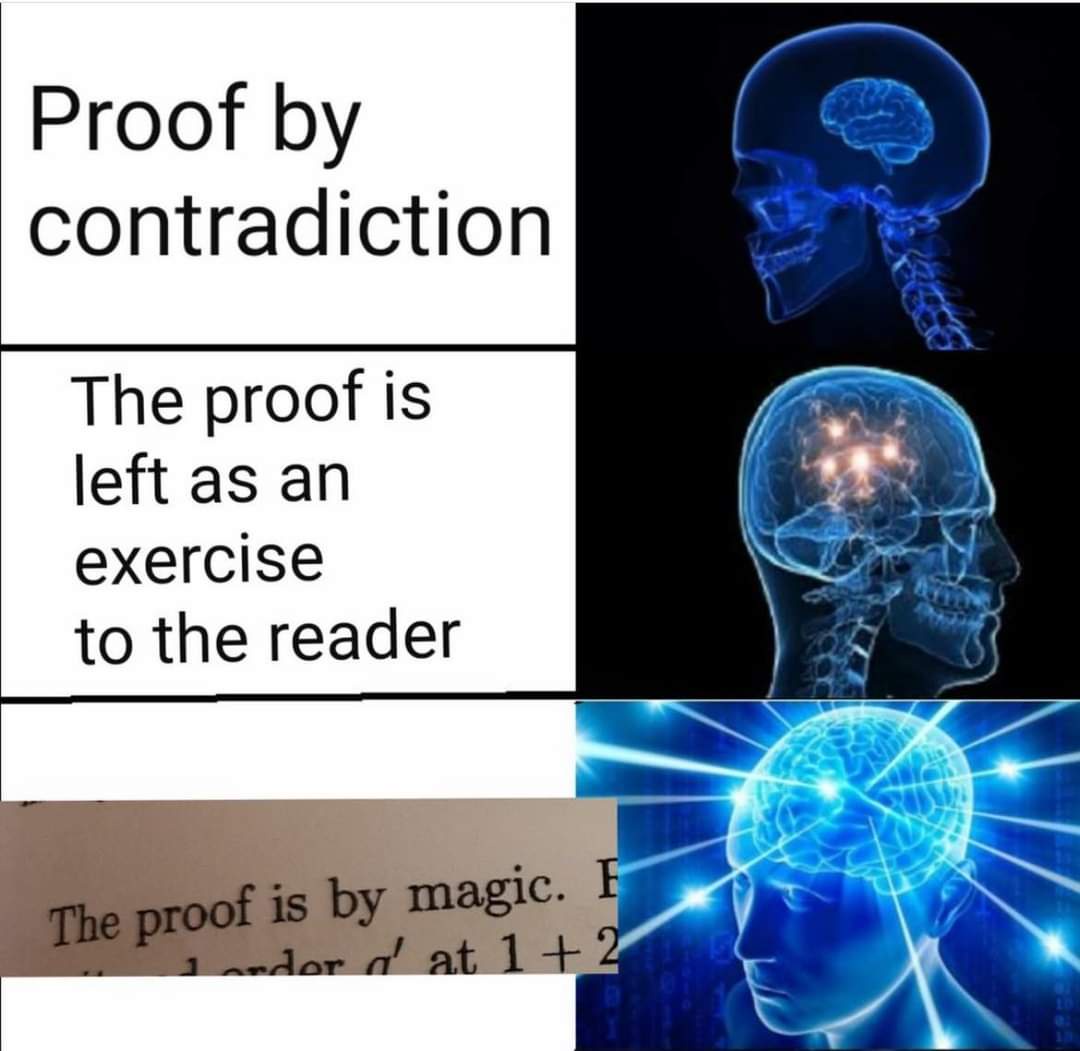}
    \caption{An image circulating among students during the course.}
    \label{fig:proofByMagic}
\end{figure}

Conversely, Isabelle's proof automation features were sometimes too strong for the simple introductory proofs students were tasked with at the beginning. Isabelle's features such as \texttt{apply(auto)} and \texttt{sledgehammer} were often able to solve entire (parts of) lemmas. To describe the abstraction of important proof steps, students coined the term ``proof by magic'' (cf. \cref{fig:proofByMagic})---alluding to the fact that it was oftentimes unclear, what rules were exactly being applied and why.

It should further be noted that---although using an ITP introduced the difficulties described---having a graphical interface displaying clear subgoals as well as allowing users to search for simplification rules and lemmas was frequently described as making the proving process more manageable. One drawback of the search functionality for proof rules was the amount of rules shipped with Isabelle which made quick searches to remind oneself of proof rules an unnecessarily long endeavor at times.

\section{Overcoming Challenges} \label{sec:overcomingChallenges}
To overcome the difficulties described in \cref{sec:challenges}, students were encouraged to and ultimately organically adopted following solutions:
\begin{enumerate}
    \item \label{lst: provingInGroups}
    \textbf{Proving in groups (Addressing the prerequisite gap \& frustration).} To combat the broadness of knowledge required to efficiently prove with Isabelle, students worked in groups, not only exchanging ideas but also experiences regarding the practical usefulness of specific approaches to certain problems as well as simplification rules and theorems.
    Additionally, being able to vent about one's frustration with Isabelle was found to increase the students' endurance.
    Furthermore, in practically forcing students to clearly communicate their thoughts to help others or ask questions, they implicitly adopted the pedagogical method of learning by teaching.
    \item
    \textbf{Extensions of the curriculum (Addressing the prerequisite gap).} To bridge the gap between secondary-school mathematics and the mathematical rigor required by Isabelle, students were required to self-study topics unknown to them. This combined with solution~\ref{lst: provingInGroups} ultimately played a major role in the students becoming more mathematically mature and being capable of working independently.
    \item 
    \textbf{Writing proofs by hand (Addressing rigor \& ``proof by magic'').} 
    To ease the transition into high-rigor formalization, students were encouraged to write pen-and-paper proof-sketches before formalizing. By mapping out the intermediate proof steps manually first, students could use automation tools like \texttt{apply(auto)} to verify specific logical transitions they already understood, rather than relying on them blindly.
    \item
    \textbf{Creating a cheat-sheet of proof rules and lemmas (Addressing look-up time).} To make navigating the amount of proof rules and lemmas found in Isabelle more manageable, one student created and shared a cheat sheet summarizing the most important rules featured in the introductory propositional logic section of the course. 
\end{enumerate}

\section{Assessment of the outcome}
    \label{sec:outcome}

With the exception of two students who experienced significant difficulties and disengaged, the vast majority acquired foundational problem-solving competence in Isabelle, with some even exceeding this level substantially. 
The overarching goal of formalizing the RSA crypto system was achieved, though the export remained unfinished.

There was no systematic or quantifiable assessment conducted. There are several reasons for this: 
\begin{enumerate*}[label=(\arabic*)]
    \item 
        The course was designed as a pilot project aiming at gaining a qualitative insight on how to design and teach such in formats.
    \item 
        In contrast to regular school or university courses, no grades were awarded. Doing so would have contradicted the DSA's pedagogical concept.
    \item 
        The overarching concept of a joined formalization project and the strong focus on group work made individual assessments hard to conduct. Moreover,
    \item 
        such an assessment would have consumed more course time.
\end{enumerate*}




\section{Conclusion} \label{sec:conclusion}
In this paper, we have shown the planning and concrete execution of an intensive block-course for highly gifted secondary school students focused on interactive theorem proving with Isabelle. The students were paired into groups based on prerequisite knowledge and local proximity of their residencies. The tasks assigned to groups varied from gaining familiarity with Isabelle over formalizing algebraic group properties to ultimately proving the correctness of RSA. For teaching the following methods were used in decreasing frequency: self-directed learning, group presentations, and classical lecture-style.
The challenges faced were threefold:
\begin{enumerate*}[label=(\arabic*)]
    \item 
        Using Isabelle required extensive prerequisite knowledge, taking up valuable time and 
    \item
        increasing frustration among students. 
    \item   
        Isabelle's proof automation features such as \texttt{apply(auto)} and \texttt{sledgehammer} were found to sometimes be too strong for didactic contexts, leading to what students described as 'proof by magic', although they could sometimes help stuck students in getting an idea for a proof.
\end{enumerate*}

Combatting the challenges involved increasing group work, facilitating student-led lessons to bridge prerequisite gaps and encouraging the planning of proofs with pen and paper before formalization. Although this paper describes the experienced issues of pre-university education in Isabelle, it should be noted that having a graphical interface to view the current subgoals within a proof as well as being able to browse Isabelle's methods and tactics was generally seen as useful by students.

Based upon the findings described, we suggest the following possibilities for further improvement, should a similar course be held again:
\begin{enumerate}
    \item \textbf{More time allocated for dynamically accommodating differing student prerequisites through targeted supplementary instruction and self-study.}
    \item \textbf{Focus on group work.}
    \item \textbf{A didactical version of Isabelle.} This version should allow the instructors to easily and flexibly fine-tune included theorems beyond importing selected theories. Even when, for instance, only importing the theory for groups, students are currently given more building blocks than required, thus making the overall process of proving more difficult. A similar observation was made in the context of Coq by \cite{KerjeanMayeroRousselin2025}. Furthermore, the rules/theorems used by \texttt{apply(auto)} should be made more transparent and easily understandable. 
    \item \textbf{Exclusion of any rigorous treatment of mathematical logic.} Teaching the rigorous theoretical foundations of mathematical logic is unnecessary for practical ITP usage, much like understanding vehicle mechanics is not a strict prerequisite for driving.
    \item 
        \textbf{A script tailored to the level of students nearing the end of high school}—which is, in fact, not substantially different from that of first-year university students—should be used.

        The script should begin with instructions for installing the software and then proceed to Isar proofs, starting with foundational arguments that students are likely to know from school mathematics. Concepts from computer science and mathematics should subsequently be introduced step by step.
        Ideally, the script should also include concise summaries of commonly used proof rules and lemmas.
\end{enumerate}

Given the significant potential for refining both the general introduction to Isabelle and the formalization tasks, we anticipate that future iterations utilizing the improvements outlined should achieve much greater success.
Regarding the long-term goal of integrating proof assistants into first-year university education, these observations suggest the need for pedagogically tailored introductions to/interactions with ITPs in order to fully reap their benefits. 
While the \emph{introduction to} aspect (to the authors' knowledge) remains largely unaddressed, there has been work on pedagogically improving \emph{interactions with} ITPs: ``ProofBuddy'' \cite{KarstenProofBuddyProofAssistant2023} allows instructors to configure linters to disallow the use of automatic tactics and introduce/allow features depending on the activity and exercise. Furthermore, the software allows instructors to monitor students' progress and collect data on their behavior (mainly theories sent for automated verification), allowing for more quantitative studies to be done and the course material to be better adapted to the students' problems. 
``Waterproof'' \cite{WemmenhoveWaterproofEducationalSoftware2024} is a software based on Coq which through a custom proof language more similar to that of handwritten proofs as well as a system not requiring justifications for basic statements may aid in reducing frustration among students.
In light of the experiences made, we believe that such software could be of great pedagogical benefit to  similar courses in the future.


\bibliographystyle{eptcs}
\bibliography{eptcs}

\begin{thebibliography}{10}
\providecommand{\bibitemdeclare}[2]{}
\providecommand{\surnamestart}{}
\providecommand{\surnameend}{}
\providecommand{\urlprefix}{Available at }
\providecommand{\url}[1]{\texttt{#1}}
\providecommand{\href}[2]{\texttt{#2}}
\providecommand{\urlalt}[2]{\href{#1}{#2}}
\providecommand{\doi}[1]{doi:\urlalt{https://doi.org/#1}{#1}}
\providecommand{\eprint}[1]{arXiv:\urlalt{https://arxiv.org/abs/#1}{#1}}
\providecommand{\bibinfo}[2]{#2}

\bibitemdeclare{book}{AndersonKrathwohl01}
\bibitem{AndersonKrathwohl01}
\bibinfo{editor}{Lorin~W. \surnamestart Anderson\surnameend} \& \bibinfo{editor}{David~R. \surnamestart Krathwohl\surnameend}, editors (\bibinfo{year}{2001}): \emph{\bibinfo{title}{A Taxonomy for Learning, Teaching, and Assessing: A Revision of Bloom's Taxonomy of Educational Objectives}}.
\newblock \bibinfo{publisher}{Longman}, \bibinfo{address}{New York}.

\bibitemdeclare{inproceedings}{BoldoClementHamelinMayeroRousselin2025}
\bibitem{BoldoClementHamelinMayeroRousselin2025}
\bibinfo{author}{Sylvie \surnamestart Boldo\surnameend}, \bibinfo{author}{Fran{\c{c}}ois \surnamestart Cl{\'e}ment\surnameend}, \bibinfo{author}{David \surnamestart Hamelin\surnameend}, \bibinfo{author}{Micaela \surnamestart Mayero\surnameend} \& \bibinfo{author}{Pierre \surnamestart Rousselin\surnameend} (\bibinfo{year}{2025}): \emph{\bibinfo{title}{Teaching Divisibility and Binomials with Coq}}.
\newblock In: {\slshape \bibinfo{booktitle}{Theorem Proving Components for Educational Software 2024}}, {\slshape \bibinfo{series}{Electronic Proceedings in Theoretical Computer Science}} \bibinfo{volume}{419}, pp. \bibinfo{pages}{124--139}, \doi{10.4204/EPTCS.419.8}.
\newblock \eprint{2404.12676}.

\bibitemdeclare{misc}{EurydiceStatistikBildungseinrichtungenGermany}
\bibitem{EurydiceStatistikBildungseinrichtungenGermany}
\bibinfo{author}{\surnamestart {{European Education and Culture Executive Agency}}\surnameend} (\bibinfo{year}{2026}): \emph{\bibinfo{title}{Germany: Statistik der Bildungseinrichtungen}}.
\newblock \urlprefix\url{https://eurydice.eacea.ec.europa.eu/de/eurypedia/germany/statistik-der-bildungseinrichtungen}.
\newblock \bibinfo{note}{Last update: 9 March 2026; accessed 6 May 2026}.

\bibitemdeclare{misc}{JugendTrainiertMathematik}
\bibitem{JugendTrainiertMathematik}
\bibinfo{author}{Bildung \&~Begabung \surnamestart gGmbH\surnameend}: \emph{\bibinfo{title}{Jugend trainiert Mathematik}}.
\newblock \urlprefix\url{https://www.mathe-wettbewerbe.de/jugend-trainiert-mathematik}.
\newblock \bibinfo{note}{Accessed 11 May 2026}.

\bibitemdeclare{misc}{BWINF}
\bibitem{BWINF}
\bibinfo{author}{BWINF \surnamestart gGmbH\surnameend}: \emph{\bibinfo{title}{Bundesweite Informatikwettbewerbe: BWINF}}.
\newblock \urlprefix\url{https://bwinf.de/}.
\newblock \bibinfo{note}{Accessed 11 May 2026}.

\bibitemdeclare{article}{KarstenProofBuddyProofAssistant2023}
\bibitem{KarstenProofBuddyProofAssistant2023}
\bibinfo{author}{Nadine \surnamestart Karsten\surnameend}, \bibinfo{author}{Frederik~Krogsdal \surnamestart Jacobsen\surnameend}, \bibinfo{author}{Kim~Jana \surnamestart Eiken\surnameend}, \bibinfo{author}{Uwe \surnamestart Nestmann\surnameend} \& \bibinfo{author}{J{\o}rgen \surnamestart Villadsen\surnameend} (\bibinfo{year}{2023}): \emph{\bibinfo{title}{{ProofBuddy}: A Proof Assistant for Learning and Monitoring}}.
\newblock {\slshape \bibinfo{journal}{Electronic Proceedings in Theoretical Computer Science}} \bibinfo{volume}{382}, pp. \bibinfo{pages}{1--21}, \doi{10.4204/EPTCS.382.1}.
\newblock \eprint{2308.06970}.

\bibitemdeclare{inproceedings}{KerjeanMayeroRousselin2025}
\bibitem{KerjeanMayeroRousselin2025}
\bibinfo{author}{Marie \surnamestart Kerjean\surnameend}, \bibinfo{author}{Micaela \surnamestart Mayero\surnameend} \& \bibinfo{author}{Pierre \surnamestart Rousselin\surnameend} (\bibinfo{year}{2025}): \emph{\bibinfo{title}{Maths with Coq in L1, a pedagogical experiment}}.
\newblock In \bibinfo{editor}{J.~\surnamestart Narboux\surnameend}, \bibinfo{editor}{W.~\surnamestart Neuper\surnameend} \& \bibinfo{editor}{P.~\surnamestart Quaresma\surnameend}, editors: {\slshape \bibinfo{booktitle}{Theorem Proving Components for Educational Software 2024 (ThEdu'24)}}, {\slshape \bibinfo{series}{Electronic Proceedings in Theoretical Computer Science}} \bibinfo{volume}{419}, pp. \bibinfo{pages}{112--123}, \doi{10.4204/EPTCS.419.7}.
\newblock \eprint{2505.05990}.

\bibitemdeclare{phdthesis}{Leikhof2021JugendlicheMigrationshintergrund}
\bibitem{Leikhof2021JugendlicheMigrationshintergrund}
\bibinfo{author}{Ulrike \surnamestart Leikhof\surnameend} (\bibinfo{year}{2021}): \emph{\bibinfo{title}{Jugendliche mit Migrationshintergrund in der Begabungsf{\"o}rderung: eine Bestandsaufnahme}}.
\newblock Ph.D. thesis, \bibinfo{school}{Universit{\"a}t zu K{\"o}ln}.
\newblock \urlprefix\url{https://nbn-resolving.org/urn:nbn:de:hbz:38-538348}.
\newblock \bibinfo{note}{Inauguraldissertation, Humanwissenschaftliche Fakult{\"a}t; accepted October 2021}.

\bibitemdeclare{misc}{Luckhardt26}
\bibitem{Luckhardt26}
\bibinfo{author}{Daniel \surnamestart Luckhardt\surnameend} (\bibinfo{year}{2026}): \emph{\bibinfo{title}{{Isabelle Outreach Project: RSA} --- {ThEdu'26} Companion Release}}.
\newblock \bibinfo{howpublished}{Zenodo}, \doi{10.5281/zenodo.24834359}.
\newblock \bibinfo{note}{Version v1.0.0}.

\bibitemdeclare{misc}{DestatisStudienberechtigtenquote}
\bibitem{DestatisStudienberechtigtenquote}
\bibinfo{author}{\surnamestart {{Statistisches Bundesamt}}\surnameend} (\bibinfo{year}{2023}): \emph{\bibinfo{title}{Schulen: Studienberechtigtenquote}}.
\newblock \urlprefix\url{https://www.destatis.de/DE/Themen/Gesellschaft-Umwelt/Bildung-Forschung-Kultur/Schulen/Tabellen/studienberechtigtenquote.html}.
\newblock \bibinfo{note}{Last update: 27 February 2023; accessed 6 May 2026}.

\bibitemdeclare{misc}{DestatisStudienberechtigte2024}
\bibitem{DestatisStudienberechtigte2024}
\bibinfo{author}{\surnamestart {{Statistisches Bundesamt}}\surnameend} (\bibinfo{year}{2025}): \emph{\bibinfo{title}{Zahl der Studienberechtigten 2024 um 1,7\,\% gesunken}}.
\newblock \urlprefix\url{https://www.destatis.de/DE/Presse/Pressemitteilungen/2025/02/PD25_073_21.html}.
\newblock \bibinfo{note}{Pressemitteilung Nr. 073 vom 26. Februar 2025; accessed 11 May 2026}.

\bibitemdeclare{inproceedings}{TelesSantosQuaresma2023}
\bibitem{TelesSantosQuaresma2023}
\bibinfo{author}{Joana \surnamestart Teles\surnameend}, \bibinfo{author}{Vanda \surnamestart Santos\surnameend} \& \bibinfo{author}{Pedro \surnamestart Quaresma\surnameend} (\bibinfo{year}{2023}): \emph{\bibinfo{title}{A Rule-based Theorem Prover: an Introduction to Proofs in Secondary Schools}}.
\newblock In: {\slshape \bibinfo{booktitle}{Theorem Proving Components for Educational Software 2022}}, {\slshape \bibinfo{series}{Electronic Proceedings in Theoretical Computer Science}} \bibinfo{volume}{375}, pp. \bibinfo{pages}{24--37}, \doi{10.4204/EPTCS.375.3}.
\newblock \eprint{2303.05863}.

\bibitemdeclare{techreport}{FirstYearTwoProofAssistants2024}
\bibitem{FirstYearTwoProofAssistants2024}
\bibinfo{author}{Fr{\'e}d{\'e}ric \surnamestart Tran~Minh\surnameend} (\bibinfo{year}{2023}): \emph{\bibinfo{title}{Use of two proof assistants in an introduction to proof course: an experiment}}.
\newblock \bibinfo{type}{Research Report}, \bibinfo{institution}{LCIS, Grenoble-INP}.
\newblock \urlprefix\url{https://hal.science/hal-04705617}.
\newblock \bibinfo{note}{HAL Id: hal-04705617, version 1}.

\bibitemdeclare{book}{VanDerWaerdenAlgebra1955}
\bibitem{VanDerWaerdenAlgebra1955}
\bibinfo{author}{B.~L. \surnamestart van~der Waerden\surnameend} (\bibinfo{year}{1955}): \emph{\bibinfo{title}{Algebra}}, \bibinfo{edition}{fourth} edition.
\newblock {\slshape \bibinfo{series}{Die Grundlehren der mathematischen Wissenschaften in Einzeldarstellungen}}~\bibinfo{volume}{33}, \bibinfo{publisher}{Springer-Verlag}, \bibinfo{address}{Berlin, Heidelberg}, \doi{10.1007/978-3-662-01248-2}.
\newblock \bibinfo{note}{Originally published in 1936}.

\bibitemdeclare{article}{WemmenhoveWaterproofEducationalSoftware2024}
\bibitem{WemmenhoveWaterproofEducationalSoftware2024}
\bibinfo{author}{Jelle \surnamestart Wemmenhove\surnameend}, \bibinfo{author}{Dick \surnamestart Arends\surnameend}, \bibinfo{author}{Thijs \surnamestart Beurskens\surnameend}, \bibinfo{author}{Maitreyee \surnamestart Bhaid\surnameend}, \bibinfo{author}{Sean \surnamestart McCarren\surnameend}, \bibinfo{author}{Jan \surnamestart Moraal\surnameend}, \bibinfo{author}{Diego~Rivera \surnamestart Garrido\surnameend}, \bibinfo{author}{David \surnamestart Tuin\surnameend}, \bibinfo{author}{Malcolm \surnamestart Vassallo\surnameend}, \bibinfo{author}{Pieter \surnamestart Wils\surnameend} \& \bibinfo{author}{Jim \surnamestart Portegies\surnameend} (\bibinfo{year}{2024}): \emph{\bibinfo{title}{Waterproof: Educational Software for Learning How to Write Mathematical Proofs}}.
\newblock {\slshape \bibinfo{journal}{Electronic Proceedings in Theoretical Computer Science}} \bibinfo{volume}{400}, pp. \bibinfo{pages}{96--119}, \doi{10.4204/EPTCS.400.7}.

\end{thebibliography}

\appendix

\section{Selection of students to the Deutsche SchülerAkademie}
    \label{sec:selectiveness}

There has not been much published academic research on the demography and sociology of the participants of the Deutsche SchülerAkademie (DSA), a notable exception being \cite{Leikhof2021JugendlicheMigrationshintergrund}.
For the purpose of this section we will describe the selection process, state some key figures, and estimate the resulting selectiveness through a simple tournament model.
The selection criteria, whose application is basically left to the students' teachers, aim for a student who is ``highly capable, motivated, and open to new experiences, [with] broad-ranging interests (a special interest in only one subject area is not sufficient)'' \footnote{\label{LeikhofPersonalCommunication}Ulrike Leikhof (2026): \textit{Personal communication}. Leitung Akademie, Bildung \& Begabung.}.

Students must pass the following main filters to reach the DSA:
\begin{enumerate}[label=(\arabic*)]
    \item\label{lst:Abi}
        their school (or the school's branch they are attending) must lead to the general qualification for university entrance (Allgemeine Hochschulreife);
    \item
        their school must decide to nominate candidates for the DSA;
    \item\label{lst:best} 
        their school must nominate them (1 or 2 candidates per school, more in some cases);
    \item 
        they must apply for the DSA;
    \item 
        they must get a place in the DSA (decision by lot with consideration of additional demographic factors such as gender).
\end{enumerate}
Alternatively, candidates may directly apply to the DSA, but their share is only about 5~\% and will be neglected in this discussion\footref{LeikhofPersonalCommunication}.
In Germany there are currently about 7,000 schools potentially offering graduation with the general qualification required for university entrance, though 6,000 may be a more reasonable approximation (including Gymnasium, Gesamtschule, and Waldorfschule) \cite{EurydiceStatistikBildungseinrichtungenGermany}.
Of these, about 1200 schools exercise their freedom to nominate students to the DSA, contributing to
an annual number of candidates between 2,200 and 2,500\footref{LeikhofPersonalCommunication}.
Each year about 300,000 people obtain the general qualification for university entrance \cite{DestatisStudienberechtigtenquote,DestatisStudienberechtigte2024}.
This leads to an average of about 50 students per school.
When considering the types of schools most likely to nominate candidates (the Gymnasium), about 70 to 100 students graduate at each school based on the authors' experience.
Finally, the size of an age cohort at graduation age is about 800,000 today

To sum up, we will give a rough calculation for the selectiveness corresponding the non-random filters \cref{lst:Abi,lst:best}.
To do so, we assume that each school has a constant number $n$ of students per cohort and nominates 2 students.
For simplicity, we consider the simplified nomination process in which each school nominates 4 students every 2 years out of 2 age cohorts, meaning among $2n$.
This constitutes a standard tournament selection.
Modelling the $2n$ students with uniformly distributed random variables $X_1, \ldots, X_{2n} $ in $[0,1]$ being interpreted as their quality, we are interested in estimating the $q$-quantile of the third-best student given a confidence $c$.
Let $U_{2n-3}$ be the random variable for the fourth-best student.
Its density is known to be given by the $
        f_{2n-3,4} = \lambda x.\, \frac{1}{B(2n-3,4)} x^{2n-3-1} (1-x)^{4-1} 
$ (with $B$ being the Beta function).
Thus $ \Pr ( U_{2n-3} \geq q ) 
    = 1-\sum_{j=0}^{3} \binom{2n}{j}(1-q)^j q^{2n-j}
$.
As only $\nicefrac{3}{8}$ of an age cohort obtain the general qualification for university entrance, $\nicefrac{3q}{8}$ represents the actual top fraction of the total population.
The following table states the top fractions for a number of values for confidence and $n$.
\[
\begin{array}{c|ccc}
    \text{Confidence} & n=50 & n=750 & n=100 \\
    \hline
    90\% & 2.46\% & 1.65\% & 1.24\% \\
    95\% & 2.84\% & 1.91\% & 1.44\% \\
    0.9^{1/16}\approx 99.34\% & 3.83\% & 2.59\% & 1.95\%
\end{array}
\]


\newpage

\section{Assignment to Group 5}
\label{sec:group5_assignment}
{
    \centering
    \includegraphics[width=1.1\linewidth]{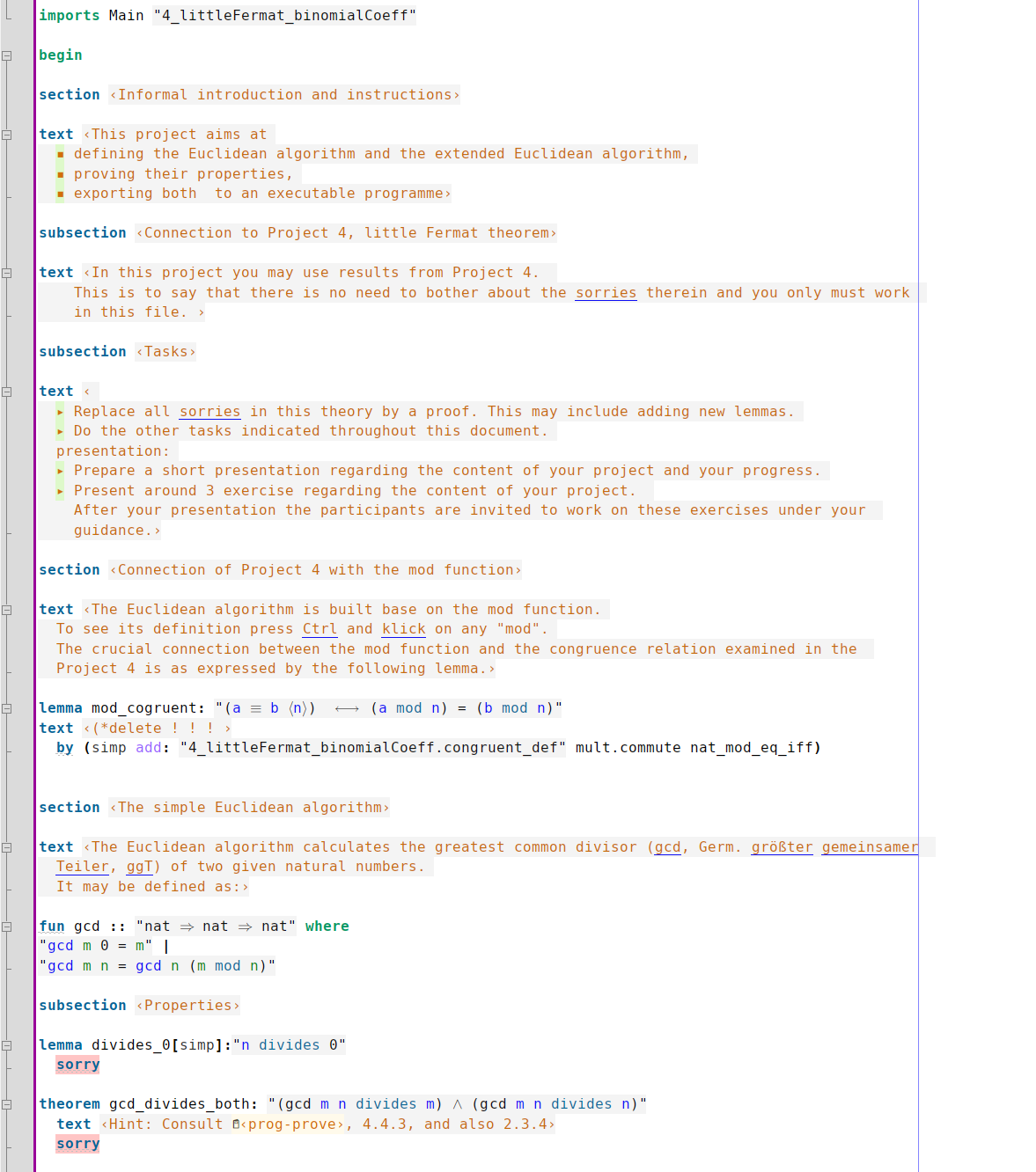}

    \includegraphics[width=1.1\linewidth]{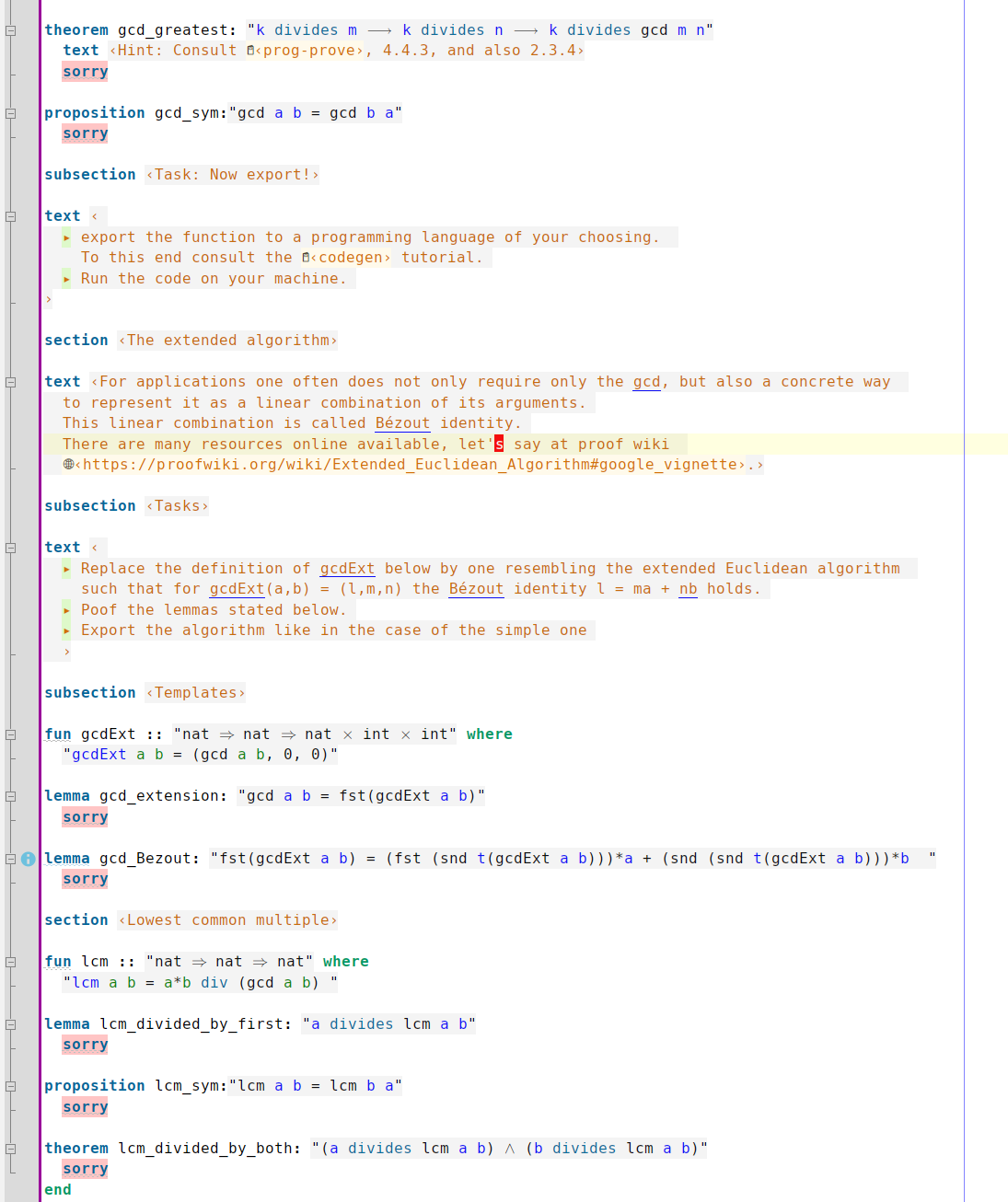}
}

\end{document}